\documentclass[runningheads]{llncs}

\usepackage[T1]{fontenc}
\usepackage{graphicx}
\usepackage{amsmath,amssymb}
\usepackage{booktabs}
\usepackage{multirow}
\usepackage{makecell}
\usepackage[table]{xcolor}
\usepackage{url}
\usepackage{enumitem}
\usepackage{array}
\usepackage{xspace}
\usepackage[colorlinks=true,linkcolor=blue!55!black,citecolor=green!45!black,urlcolor=blue!55!black]{hyperref}

\graphicspath{{figures/}}

\definecolor{headergray}{RGB}{238,241,245}
\definecolor{bestgreen}{RGB}{210,238,221}
\definecolor{secondgreen}{RGB}{232,247,238}

\newcommand{\datasetname}{BLID\xspace}

\begin{document}

\title{Decoding User Satisfaction from EEG During Generated Image Evaluation}
\titlerunning{EEG Satisfaction Decoding}

\author{
Junzi Zhang\inst{1} \and
Yuxuan Chen\inst{2} \and
Weijie Tu\inst{3} \and
Yue Yao\inst{1}\thanks{Corresponding author.} \and
Tom Gedeon\inst{4}
}
\authorrunning{J. Zhang et al.}

\institute{
Shandong University, China\\
\email{junzizhang661@gmail.com, yaoyorke@gmail.com}
\and
The Chinese University of Hong Kong, Shenzhen, China\\
\email{yuxuanchen5@link.cuhk.edu.cn}
\and
Australian National University, Australia\\
\email{weijie.tu@anu.edu.au}
\and
Curtin University, Australia\\
\email{Tom.Gedeon@curtin.edu.au}
}

\maketitle

\begin{abstract}
Evaluating text-to-image generation typically relies on automatic metrics or explicit user ratings, which capture useful but incomplete views of user satisfaction. Can user satisfaction with generated images be inferred from EEG activity during generated-image evaluation? We study this question as an EEG decoding problem. We introduce \datasetname, a generated-image evaluation EEG dataset collected from 10 participants, containing 1,300 trials with consistency-checked satisfied/unsatisfied labels. We benchmark both handcrafted classifiers and end-to-end EEG models for binary satisfaction decoding. LaBraM achieves the best performance with 80.68\% accuracy and 87.91\% AUROC under a within-subject protocol, while SVM reaches 77.85\% accuracy and 86.58\% AUROC. Temporal, spatial, and subject-level analyses further characterize how decoding performance varies across EEG windows, channels, and participants. These results provide initial evidence that EEG carries satisfaction-related information during generated-image evaluation.

\end{abstract}

\section{Introduction}
Text-to-image generation models have become increasingly capable of producing visually realistic and semantically rich images from natural language prompts~\cite{ramesh2022hierarchical,saharia2022photorealistic,rombach2022high}. Despite this progress, evaluating whether a generated image actually satisfies a user remains difficult. Automatic metrics such as distributional quality scores~\cite{salimans2016improved,heusel2017gans}, CLIP-based similarity~\cite{radford2021learning,hessel2021clipscore}, VQA-based consistency~\cite{hu2023tifa,lin2024evaluating}, or aesthetic scores~\cite{murray2012ava} can measure specific aspects of image quality, but they are only indirect proxies for user satisfaction. Human ratings are more direct, but they require explicit behavioral feedback and may provide limited access to implicit satisfaction-related responses during generated-image evaluation.

Satisfaction is related to affect, but it is not equivalent to ordinary emotion recognition. EEG emotion recognition is often formulated around affective responses to standardized stimuli or affective categories~\cite{koelstra2012deap,zheng2015investigating}. In psychology and consumer research, satisfaction is commonly modeled as an evaluative judgment shaped by expectations, perceived performance, and disconfirmation~\cite{oliver1980cognitive}. Later work further shows that satisfaction depends on both cognitive and affective components, including attribute-level evaluation and consumption emotions~\cite{westbrook1991dimensionality,oliver1993cognitive,homburg2006role}. This makes satisfaction decoding different from recognizing basic affective states such as happiness, fear, or anger: the signal of interest is tied to whether an observed output meets a user's task-specific expectation. In generated-image evaluation, this expectation is grounded in the prompt, the visual content, and the user's subjective standard for acceptability.

Electroencephalography (EEG) offers a complementary way to study these implicit evaluative responses. EEG has high temporal resolution and has been used to decode cognitive states such as attention, error processing, workload, affect, and user satisfaction in interactive systems~\cite{holroyd2002neural,roy2019eeg,ye2022brain,kim2022electroencephalography}. In generated-image evaluation, a user must compare the prompt with the image, detect mismatches, judge visual quality, and decide whether the result is acceptable. These processes may leave measurable traces in EEG recorded during the evaluation process. However, it remains unclear whether such signals are sufficiently stable to support user satisfaction decoding in this setting.

\begin{figure}[t]
  \centering
  \begin{minipage}[c]{0.56\linewidth}
    \centering
    \includegraphics[width=\linewidth]{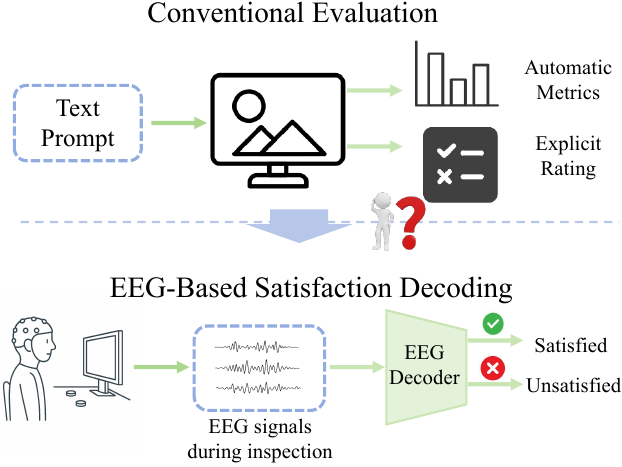}
  \end{minipage}\hfill
  \begin{minipage}[c]{0.39\linewidth}
    \caption{Motivation and task formulation. Existing generated-image evaluation mainly relies on automatic metrics or explicit user ratings. We study whether EEG recorded during generated-image evaluation contains satisfaction-related information that can be decoded as a binary satisfied/unsatisfied judgment.}
  \end{minipage}
  \label{fig:motivation}
\end{figure}

As summarized in Fig.~\ref{fig:motivation}, this paper focuses on a narrow and defensible question: \emph{Can EEG recorded while users evaluate generated images decode whether they are satisfied with the result?} We treat generated-image satisfaction decoding as a core EEG analysis problem and evaluate whether binary satisfied/unsatisfied judgments can be predicted from neural activity collected during generated-image evaluation.

We collect and analyze \datasetname, a generated-image evaluation EEG dataset. Participants view prompt-image pairs, provide binary satisfaction judgments, and repeat the judgment for consistency checking. We then use EEG segments recorded during the evaluation process to train and evaluate satisfaction decoders. In addition to standard classification results, we analyze temporal windows, spatial channel contributions, and individual differences.

Our contributions are:
\begin{itemize}[leftmargin=*,nosep]
  \item We formulate generated-image user satisfaction decoding as an EEG analysis problem.
  \item We introduce \datasetname, a generated-image evaluation EEG dataset with 10 participants, 1,300 raw trials, and consistency-checked satisfied/unsatisfied labels.
  \item We benchmark multiple EEG decoding models and show that satisfaction is decodable from EEG, with LaBraM reaching 80.68\% accuracy and 87.91\% AUROC under within-subject evaluation.
  \item We provide temporal, spatial, and subject-level analyses to clarify the scope and limitations of the decoded signal.
\end{itemize}

\section{Related Work}
\subsection{EEG-Based Implicit Feedback and Satisfaction Modeling}
EEG has been widely studied as an implicit feedback source in brain-computer interfaces and adaptive human-computer interaction~\cite{wolpaw2002brain}. Prior work has connected EEG activity with error-related processing, attention, cognitive workload, affective state, and user satisfaction during interaction~\cite{holroyd2002neural,roy2019eeg,ye2022brain,kim2022electroencephalography}. For example, EEG-based implicit feedback has been used to model satisfaction in interactive information access~\cite{ye2022brain}, and EEG activity has also been linked to user satisfaction in human-robot control settings~\cite{kim2022electroencephalography}. These studies suggest that evaluative states can be reflected in EEG. However, generated-image evaluation poses a different satisfaction problem: users must compare a text prompt with visual content, detect mismatches, judge perceptual quality, and decide whether the result meets their own expectation. Our work therefore studies satisfaction decoding in the specific context of generated-image evaluation rather than treating it as generic emotion recognition.

\subsection{EEG Decoding Models}
Classical EEG decoding often relies on handcrafted features and machine learning classifiers such as LDA, logistic regression, and SVM~\cite{lotte2018review,subasi2010eeg}. Riemannian covariance methods have also been widely used to represent multichannel EEG structure~\cite{barachant2012multiclass}. Recent neural models learn representations directly from raw or lightly preprocessed EEG~\cite{schirrmeister2017deep}. EEGNet uses compact convolutional filters for EEG classification~\cite{lawhern2018eegnet}, and EEG-Conformer combines convolutional feature extraction with self-attention~\cite{song2022eeg}. More recent EEG foundation models such as LaBraM and CBraMod aim to learn transferable representations from larger EEG corpora~\cite{jiang2024large,wang2024cbramod}. Our goal is not to propose a new EEG architecture, but to evaluate whether established EEG decoders can capture satisfaction-related information in generated-image evaluation. We therefore compare both handcrafted and end-to-end models under the same binary satisfaction decoding task.

\subsection{Evaluation of Generated Images}
Generated images are commonly evaluated with distributional image-quality metrics, image-text alignment metrics, perceptual or aesthetic quality metrics, VQA-style consistency checks, and human ratings~\cite{salimans2016improved,heusel2017gans,radford2021learning,hessel2021clipscore,li2022blip,murray2012ava,hu2023tifa,lin2024evaluating}. These protocols capture useful aspects of generation quality, such as semantic alignment, visual quality, and explicit preference. However, they do not directly study the user's EEG response during the evaluation process. Our work does not replace automatic metrics or human ratings; instead, it complements them by asking whether EEG contains satisfaction-related information while users evaluate generated images.

\begin{figure}[t]
  \centering
  \includegraphics[width=\linewidth]{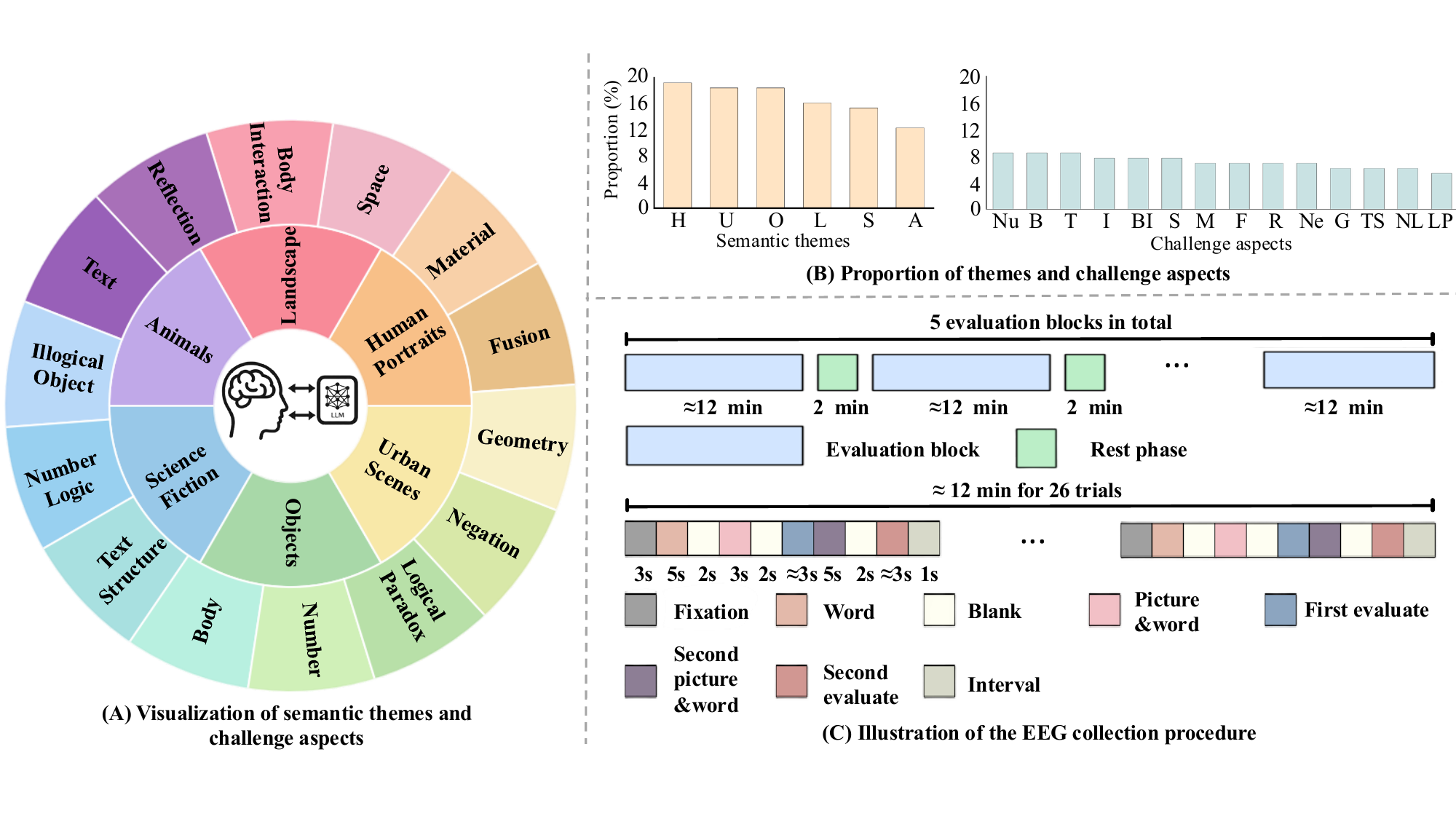}
  \caption{Overview of the \datasetname data collection paradigm. The dataset covers diverse semantic themes and challenge aspects in generated-image evaluation. Each participant completed five evaluation blocks while EEG was recorded, and each trial included a prompt, generated image, binary satisfaction judgment, and consistency check.}
  \label{fig:dataset}
\end{figure}

\section{Dataset and Experimental Paradigm}
\label{sec:dataset}
\subsection{Participants}
Ten healthy participants (mean age: 21.5 years; 4 females) with normal or corrected-to-normal vision were recruited. Each participant completed 130 generated-image evaluation trials, resulting in 1,300 raw trials in total. All participants provided written informed consent and received compensation according to local institutional standards. The study was approved by the institutional ethics committee.

\subsection{Stimuli}
We generated 450 candidate text prompts using GPT-4o~\cite{openai2024gpt4o} and selected 130 prompts through stratified sampling. As shown in Fig.~\ref{fig:dataset}, the selected prompts cover six semantic themes and 14 challenge aspects of text-to-image generation, including objective constraints such as numeracy and subjective aspects such as aesthetics. This design was intended to cover both clear generation errors and more subtle preference-related mismatches. Participants had not seen the selected prompt-image pairs before the EEG session and were not involved in prompt selection or image generation.

\subsection{EEG Recording Procedure}
EEG was recorded in a controlled laboratory environment using a 64-channel Neuracle system with active AgCl electrodes following the international 10--20 system~\cite{jasper1958ten}. The sampling rate was 1,000 Hz, and each session lasted approximately 1.5 hours.

All participants evaluated the same set of 130 prompt-image pairs, with trial order randomized for each participant. Each trial began with a fixation cross for 3 seconds, followed by a text prompt for 5 seconds and a prompt-image pair for 3 seconds. Participants then rated the image as ``Satisfied'' or ``Unsatisfied''. A second evaluation phase followed immediately. Trials with inconsistent ratings between the two evaluations were excluded to improve label reliability. A 1-second interval separated consecutive trials. The experiment contained five blocks of 26 trials, with rest periods of approximately 2 minutes between blocks. After each rest period, participants reported their attention level on a five-point scale, where 1 indicated very sleepy and 5 indicated highly focused. The average self-reported attention level was 4.07 across participants and blocks.

\subsection{Label Reliability and Retained Data}
The raw dataset contains 1,300 trials. We use the consistency check to reduce ambiguity in the satisfaction labels. After consistency filtering, we constructed a balanced within-subject dataset by randomly selecting 50 consistent trials per class for each participant, yielding 100 prompt-image trials per participant.

\section{Method}
\label{sec:method}
\subsection{Problem Formulation}
For each trial $i$, we denote the text prompt as $p_i$, the generated image as $x_i$, the EEG segment as $E_i \in \mathbb{R}^{C \times T}$, and the binary satisfaction label as $y_i \in \{0,1\}$, where $1$ indicates ``Satisfied'' and $0$ indicates ``Unsatisfied''. The goal is to learn a decoder $f_\theta$ that predicts user satisfaction from EEG:
\begin{equation}
  \hat{y}_i = f_\theta(E_i).
\end{equation}
The primary input is an EEG epoch from $[-2.3,-0.3]$ seconds relative to the behavioral response. This window retains temporal context for satisfaction-related evaluation while excluding the final 0.3 seconds closest to the response.

\subsection{EEG Preprocessing}
Ocular artifacts were automatically detected and removed from the continuous recordings using the ICA-based artifact-rejection procedure implemented in MNE-Python. Specifically, ICA was fitted to the continuous data, and EOG-related components were identified automatically using the vertical and horizontal EOG channels (VEOL, VEOU, HEOL, and HEOR) as references. The identified components were excluded before the corrected continuous signals were reconstructed and segmented into epochs. We then discarded the four EOG channels and the ECG channel, leaving 59 EEG channels for analysis. A 50 Hz notch filter was applied to reduce power-line interference. EEG epochs were extracted from $[-2.3,-0.3]$ seconds relative to response onset. For end-to-end models, preprocessing followed the configuration recommended for each backbone. For LaBraM~\cite{jiang2024large} and EEGNet~\cite{lawhern2018eegnet}, we used a 0.1--75 Hz bandpass filter; LaBraM signals were downsampled to 200 Hz with independent channel-wise z-score normalization, while EEGNet used the native 1,000 Hz sampling rate. For EEG-Conformer~\cite{song2022eeg}, we used a 1--40 Hz bandpass filter and downsampled to 256 Hz. For handcrafted feature baselines, we used the 8--45 Hz band and tangent-space covariance features~\cite{barachant2012multiclass} before classification. All data-dependent scaling operations were fitted using only the training portion of each fold and then applied to the corresponding test portion.

\begin{table}[t]
\centering
\scriptsize
\setlength{\tabcolsep}{1.8pt}
\renewcommand{\arraystretch}{1.08}
\caption{\textbf{Main results for EEG satisfaction decoding.}
Metrics are reported as mean $\pm$ standard deviation; higher values are better for all metrics.
Dark green and light green indicate the best and second-best results, respectively.}
\label{tab:model_performance}
\begin{tabular*}{\textwidth}{@{\extracolsep{\fill}}lcccccc}
\toprule
\rowcolor{headergray}
\textbf{Method} & \textbf{Acc. $\uparrow$} & \textbf{F1 $\uparrow$} & \textbf{AUC $\uparrow$} & \textbf{Recall $\uparrow$} & \textbf{GMean $\uparrow$} & \textbf{MCC $\uparrow$} \\
\midrule
\multicolumn{7}{l}{\textit{Handcrafted classifiers}} \\
LDA~\cite{lotte2018review,subasi2010eeg} & $70.18\pm1.65$ & $70.72\pm2.53$ & $74.26\pm2.81$ & $71.45\pm5.40$ & $70.01\pm1.51$ & $40.50\pm3.37$ \\
LR~\cite{lotte2018review} & $72.32\pm2.86$ & $72.06\pm3.68$ & $79.32\pm3.09$ & $72.05\pm6.62$ & $72.16\pm2.93$ & $44.85\pm5.69$ \\
SVM~\cite{lotte2018review,subasi2010eeg} & \cellcolor{secondgreen}$77.85\pm2.06$ & \cellcolor{secondgreen}$77.41\pm2.46$ & \cellcolor{secondgreen}$86.58\pm3.22$ & \cellcolor{secondgreen}$76.67\pm4.59$ & \cellcolor{secondgreen}$77.75\pm2.11$ & \cellcolor{secondgreen}$55.83\pm4.06$ \\
\midrule
\multicolumn{7}{l}{\textit{End-to-end models}} \\
EEG-Conformer~\cite{song2022eeg} & $68.00\pm1.77$ & $68.18\pm1.67$ & $72.85\pm3.27$ & $68.60\pm2.88$ & $67.94\pm1.75$ & $36.06\pm3.56$ \\
EEGNet~\cite{lawhern2018eegnet} & $70.20\pm1.75$ & $69.81\pm2.10$ & $76.20\pm1.67$ & $69.00\pm3.39$ & $70.15\pm1.77$ & $40.45\pm3.49$ \\
CBraMod~\cite{wang2024cbramod} & $77.10\pm2.01$ & $75.88\pm2.38$ & $84.78\pm1.79$ & $72.77\pm5.43$ & $76.80\pm2.00$ & $54.59\pm4.11$ \\
LaBraM~\cite{jiang2024large} & \cellcolor{bestgreen}$80.68\pm2.75$ & \cellcolor{bestgreen}$80.74\pm2.51$ & \cellcolor{bestgreen}$87.91\pm2.83$ & \cellcolor{bestgreen}$80.97\pm3.11$ & \cellcolor{bestgreen}$80.64\pm2.76$ & \cellcolor{bestgreen}$61.46\pm5.50$ \\
\bottomrule
\end{tabular*}
\vspace{-0.5em}
\end{table}

\subsection{Decoding Models}
We evaluate two families of models. The first family uses handcrafted features with classical classifiers: LDA, logistic regression, and SVM~\cite{lotte2018review,subasi2010eeg}. These baselines were trained on tangent-space covariance features using their standard solvers. The second family uses end-to-end or pretrained EEG models: EEGNet~\cite{lawhern2018eegnet}, EEG-Conformer~\cite{song2022eeg}, CBraMod~\cite{wang2024cbramod}, and LaBraM~\cite{jiang2024large}. All end-to-end EEG models were implemented in PyTorch~\cite{paszke2019pytorch} and optimized using AdamW~\cite{loshchilov2019decoupled}. For LaBraM, we fine-tuned the classification head of the pretrained checkpoint with a learning rate of $1\times10^{-4}$, a batch size of 16, and 30 training epochs. For EEGNet and EEG-Conformer, we trained the models from scratch with a learning rate of $1\times10^{-3}$, a batch size of 16, and 30 training epochs.

\subsection{Temporal Analysis}
To inspect how satisfaction decoding changes over time, we evaluate sliding windows across the EEG epoch. This analysis identifies the temporal region where decoding is strongest during the evaluation process.

\subsection{Evaluation Protocol}
The primary evaluation uses a participant-stratified five-fold protocol. In each fold, 80\% of the balanced trials from every participant are pooled for training and the remaining 20\% are pooled for testing, ensuring that every fold preserves participant representation and class balance. Results are reported as the mean and standard deviation across the five folds. This protocol evaluates held-in-participant, trial-level decoding and does not test generalization to unseen users. We report Accuracy, F1-score, AUROC, Recall, G-Mean, and MCC. Since the satisfied and unsatisfied classes are balanced during evaluation, chance-level accuracy is 50\%.

\begin{figure}[t]
  \centering
  \includegraphics[width=0.92\linewidth]{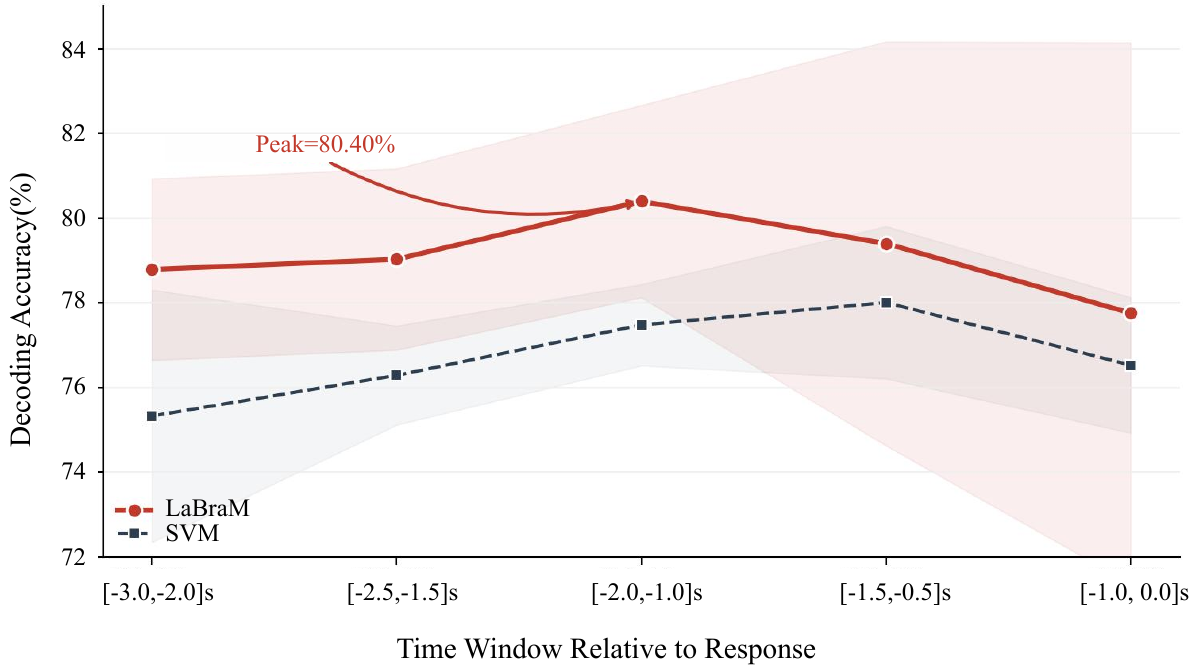}
  \caption{Time-resolved decoding analysis of user satisfaction. We evaluate representative handcrafted and end-to-end models using sliding windows across the EEG epoch. The strongest LaBraM performance appears in the $[-2.0,-1.0]$ s interval.}
  \label{fig:temporal}
\end{figure}

\section{Experiments and Results}
\label{sec:experiments}
\subsection{Can EEG Decode Satisfaction During Generated-Image Evaluation?}
Table~\ref{tab:model_performance} summarizes satisfaction decoding performance across handcrafted classifiers and end-to-end EEG models. LaBraM~\cite{jiang2024large} achieves the highest overall performance, reaching 80.68\% accuracy and 87.91\% AUROC. Among classical methods, SVM is a strong baseline with 77.85\% accuracy and 86.58\% AUROC. Since all reported models exceed the 50\% chance level under the balanced evaluation protocol, the results indicate that EEG contains information related to whether a user is satisfied with a generated image.

\subsection{Temporal Dynamics of Satisfaction Decoding}
We next analyze decoding performance across temporal windows, as shown in Fig.~\ref{fig:temporal}. Decoding was strongest around the $[-2.0,-1.0]$ second interval, where LaBraM reached 80.40\% accuracy. The temporal curve suggests that satisfaction-related information is not uniformly distributed across the EEG epoch, but instead varies across the evaluation process.

\subsection{Spatial Contribution of EEG Channels}
\begin{figure}[t]
  \centering
  \includegraphics[width=0.88\linewidth]{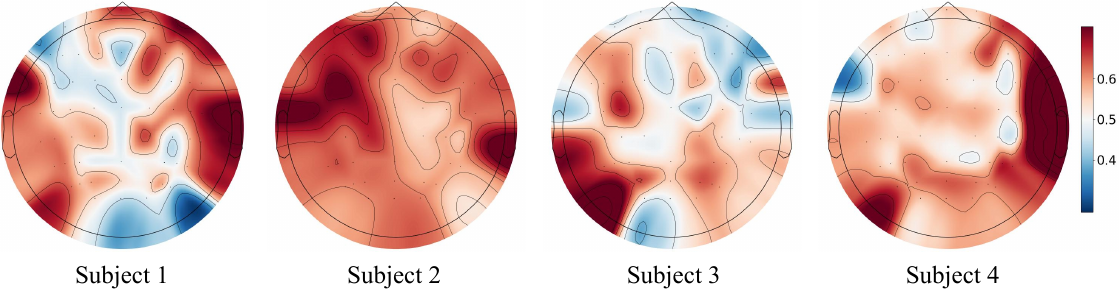}
  \caption{Channel-wise EEG analysis for satisfaction decoding. Warmer colors indicate electrodes with higher decoding accuracy for representative participants. The spatial pattern shows participant variability while highlighting informative regions for the binary satisfaction task.}
  \label{fig:channel_analysis}
\end{figure}

\begin{figure}[t]
  \centering
  \includegraphics[width=0.72\linewidth]{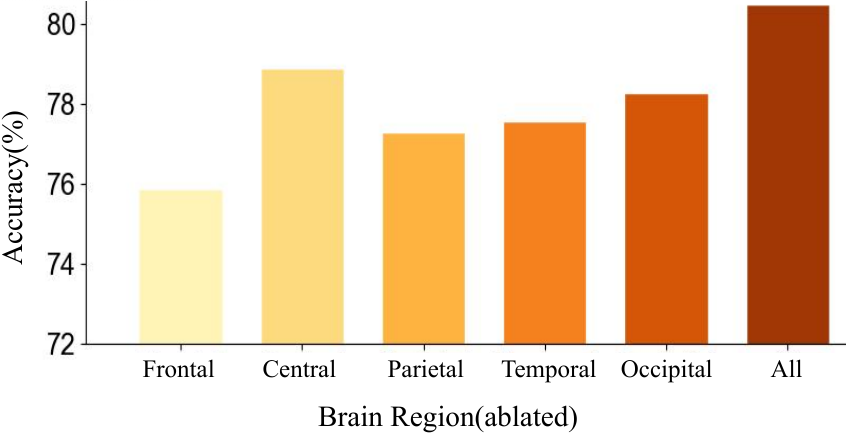}
  \caption{Brain-region ablation for satisfaction decoding. The full-channel model achieves the best accuracy, while removing frontal electrodes produces the largest observed performance drop.}
  \label{fig:region_ablation}
\end{figure}

We analyze channel-wise classification and region ablation to examine which electrode groups contribute most to satisfaction decoding. As shown in Fig.~\ref{fig:channel_analysis}, informative electrodes are not identical across participants, which is consistent with known individual variability in EEG recordings. The region-ablation analysis in Fig.~\ref{fig:region_ablation} shows that removing frontal channels produces the largest observed reduction, from 80.68\% to 75.88\%, while central channels contribute less. This pattern suggests that frontal channels are informative for this task, but it does not prove a pure satisfaction-specific neural source.

\subsection{Subject Variability}
\begin{figure}[t]
  \centering
  \includegraphics[width=0.78\linewidth]{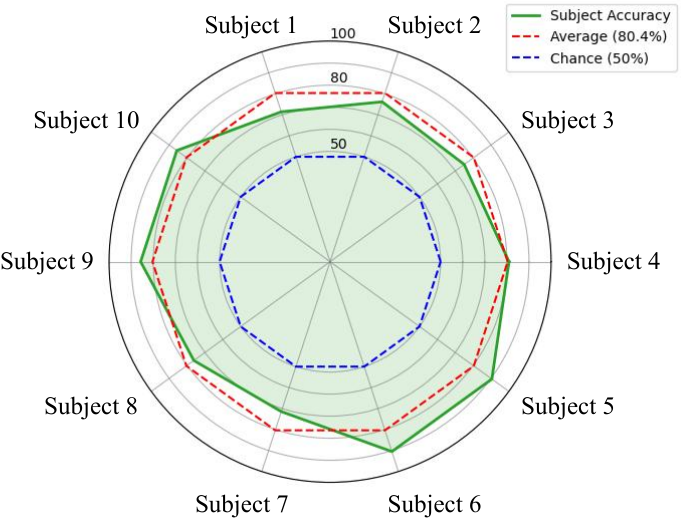}
  \caption{Subject-level decoding performance on the binary satisfaction classification task. The radar plot shows individual subject accuracies, the group average, and the 50\% chance level.}
  \label{fig:subject_radar}
\end{figure}

EEG signals vary substantially across users. We therefore inspect individual differences in decoding performance in Fig.~\ref{fig:subject_radar}. The subject-level analysis shows that all ten participants achieve accuracies above the 50\% chance level, with a group average around 80.4\%. At the same time, there is noticeable between-subject variability, reflecting the widely reported individual differences in EEG recordings~\cite{lotte2018review}. These results suggest that satisfaction-related information is present across participants while still varying in strength across individuals.

\section{Discussion}
The results suggest that user satisfaction during generated-image evaluation is decodable from EEG. This supports the use of EEG as an implicit signal for studying generated-image evaluation. At the same time, the interpretation should remain cautious. Satisfaction judgments may involve multiple cognitive processes, including visual attention, mismatch detection, uncertainty, memory of the prompt, aesthetic appraisal, and response preparation. The current decoding results show that these signals are predictive of the final satisfied/unsatisfied label, but they do not isolate a single neural mechanism.

The temporal setting is important because generated-image evaluation unfolds over time. Users first read the prompt, inspect the image, compare visual details with textual constraints, and then form a judgment. Short EEG windows may miss parts of this process. Our temporal analysis shows that decoding performance changes across the EEG epoch, supporting the use of temporally informative EEG segments for satisfaction decoding.

\section{Limitations}
This study has several limitations. First, the dataset includes 10 healthy participants and does not include clinical populations. Second, the satisfaction label is binary and cannot specify which aspect of an image caused dissatisfaction. Third, EEG satisfaction decoding may reflect multiple cognitive factors, not a pure satisfaction source. Fourth, the current analysis mainly supports within-subject decoding. Fifth, generated images are evaluated under a controlled laboratory protocol, which may differ from naturalistic image-generation workflows.

\section{Conclusion}
We presented an EEG analysis of user satisfaction during generated-image evaluation. Using consistency-checked satisfied/unsatisfied labels, we showed that satisfaction is decodable from EEG recorded during the evaluation process, with LaBraM achieving 80.68\% accuracy and 87.91\% AUROC under the current within-subject protocol. Temporal and spatial analyses further show how decoding performance varies across EEG windows and channels. Overall, the study provides a focused EEG decoding foundation for understanding implicit user satisfaction in generated-image evaluation.

\section*{Acknowledgements}
This work was supported by the Key Research and Development Program of Shandong Province, China (2025CXGC010901), and the Shandong Province Overseas Young Talents Program.


\end{document}